# Detecting Dark–Bright Exciton Mixing in a Ferroelectric with a Coherent Phonon

C. Pereyra Huelmo[1,*], Marc E. Segovia[2], Ricardo Faccio[3], and Federico Iribarne[1]

*[1]Área Matemática, DETEMA, Facultad de Química, Universidad de la República, 11800 Montevideo, Uruguay*

*[2]Computational Chemistry and Biology Group, DETEMA, Facultad de Química, Universidad de la República, 11800 Montevideo, Uruguay*

*[3]Área Física, DETEMA, Facultad de Química, Universidad de la República, 11800 Montevideo, Uruguay*

**Corresponding author: cpereyra@fq.edu.uy*

A dark exciton can lie beside a bright one without leaving any visible trace in a broad absorption line. Using first-principles calculations, we predict that a coherent phonon nevertheless exposes this hidden state in rhombohedral $BaTiO_3$. Because the vibration mixes the dark level with only one component of a bright doublet, one light polarization senses the coupling while the orthogonal one serves as a reference. The absorption peaks merge by a half width of 6 meV, but the response at twice the phonon frequency reveals the coupling at 35 meV in simulated spectra. In addition, the same lattice vibration can amplify the electron–hole displacement that underlies the bulk photovoltaic shift current.

Selection rules partition excitons into bright states, which absorb light, and dark states, whose optical transitions are forbidden. A lattice vibration can break the symmetry keeping them apart, thereby coupling the two levels so that the dark exciton borrows oscillator strength from its bright partner. When the phonon energy is close to their energy separation, this interaction hybridizes both states and can split the absorption line into two peaks. A related avoided crossing was documented in $WSe_2$ between an internal exciton transition and a vibration of an adjacent layer [1]. Spectral broadening can obscure such a splitting, raising the question of whether the polarization-resolved response to a coherent phonon still pinpoints the dark exciton once only a single peak persists.

Applying a magnetic field offers one avenue to access a dark exciton, as demonstrated in lead halide perovskite nanocrystals where it induced emission from the lowest state and confirmed its dark character [2]. Lattice dynamics affords an alternative mechanism, and in bulk crystals of the same family polar fluctuations distort the structure locally even within the cubic phase [3]. A coherent phonon instead imposes a single distortion with a defined pattern and phase. In $CH_3NH_3PbI_3$, Raman and infrared modes modulated distinct excitons and brought out dark levels situated between two bright ones [4], whereas low-frequency vibrations were proposed to couple the $1s$ and $2p$ states of $CsPbBr_3$ [5]. This principle extends to charge transport as well, where independent-particle calculations found that coherent phonons open photocurrent channels forbidden in the static crystal [6].

An oscillating absorption peak does not on its own identify a dark state, since coherent phonons also shift the energies of bright excitons [7,8] and modulate their oscillator strengths [9].

Isolating the signal at twice the phonon frequency maintains this ambiguity owing to the quadratic dependence of the static spectrum on lattice displacement, which also enters at that harmonic. As a consequence, two distinct questions must be disentangled: first, whether the measured response requires mixing with the dark level, and second, what fraction of this contribution a sequence of frozen distortions would reproduce.

In ferroelectric titanates, excitons respond to the polar distortion, and crystal symmetry restricts which can mix. Electron–hole attraction reshapes the absorption of tetragonal $BaTiO_3$ [10] and terahertz light can excite its polar phonons [11], while in $PbTiO_3$ the ferroelectric distortion splits the lowest peak [12]. Displacing one component of an $E$ phonon breaks two of the three mirror planes of rhombohedral $BaTiO_3$ [13,14], leaving a single mirror plane intact. Light polarized normal to that plane (N) reaches the member of a bright doublet that couples to a dark exciton. In turn, its partner responds to the transverse in-plane polarization (T) to provide an internal control.

Excitons also affect how far absorbed light moves charge. Earlier studies on tetragonal $BaTiO_3$ incorporated excitons into the absorption spectrum, yet kept the shift-current tensor at the *GW* level [15]. Here, we combine *GW* and Bethe–Salpeter equation (BSE) calculations with Floquet theory to compute the optical response and trace how each light polarization alters the electron–hole displacement along the polar axis, a quantity relevant to shift currents [16–19].

For our geometry, we align the polar axis P along $[11\overline{1}]$, N along $[1\overline{1}0]$, and T along $[112]$. In the ideal $R3m$ structure, an $A_2$ exciton is electric dipole forbidden [20], and the lowest singlet exciton at zero momentum, $X_D$, carries this symmetry. It lies 24–29 meV below a bright $E$ doublet, with its $k$-resolved dipoles nearly canceling at rest. Driving the $E$ mode displaced along T (mode 11) [21] preserves the mirror plane normal to N, as illustrated in Fig. 1(a). Under this reflection, $X_D$ and $B_N$ (the doublet component bright for N) are odd, and the $A_1$ exciton, bright along P, together with the other member, $B_T$, are even. Hence, the phonon mixes only states of equal parity and couples $X_D$ to $B_N$ and the $A_1$ exciton to $B_T$ (Fig. 1(b)).

Exciton states were obtained at the $G_0W_0$–BSE level [22] in GPAW [23]. The mode coordinate follows $Q_{11}(t) = A\cos\Omega t$, with a maximum atomic displacement $A = 0.020$ Å and drive energy $\hbar\Omega = 21.34$ meV. In the basis of equilibrium excitons, the Hamiltonian takes the form

$$H(t) = H_0 + Q_{11}(t)\,\Lambda + \frac{1}{2}Q_{11}^2(t)\,\Lambda_2, \qquad (1)$$

where $\Lambda$ and $\Lambda_2$ denote its first and second displacement derivatives [24]. In the Floquet picture [25–27], $B_N$ couples to the one-phonon replica of $X_D$ at $\varepsilon_{X_D} + \hbar\Omega$, with Floquet matrix element $V = A\Lambda_{X_D B_N}/2$ and detuning $\delta = \varepsilon_{B_N} - \varepsilon_{X_D} - \hbar\Omega$. On the $6^3$, $8^3$ and $10^3$ meshes $|V|$ is 4.7–5.2 meV and $\delta$ increases from 2.7 to 7.6 meV.

Next, we evaluated the causal optical response [28] with a Lorentzian half width at half maximum (HWHM) $\gamma$, whose cycle average gave the linear absorption (Fig. 2). When a weak pulse probed the crystal at delay $t_d$ [29], we extracted the component oscillating as $2\Omega t_d$ (refer to Fig. 3). Static spectra along the trajectory yielded the adiabatic contribution, where the excitons followed the lattice, and the rest of the complex signal formed the nonadiabatic part. To test specifically for $X_D$, we set only $\Lambda_{X_D B_N}$ to zero and fitted the N and T spectra jointly, allowing the competing couplings to vary (Appendix) [29].

Optical weight alone does not determine how far charge moves in the P direction when an exciton is created [30,31]. For the state $y_\alpha(\omega)$ prepared by probe $\alpha$ = N or T, the mean electron–hole displacement reads

$$\Delta r_{P,\alpha} = \frac{\int_{\mathcal{W}} y_\alpha^\dagger \, \Delta \hat{r}_P \, y_\alpha \, d\omega}{\int_{\mathcal{W}} y_\alpha^\dagger y_\alpha \, d\omega}, \qquad (2)$$

where $\Delta \hat{r}_P$ represents the electron–hole position matrix projected onto P and $\mathcal{W}$ spans $\hbar\omega = \varepsilon_{B_N} \pm 30$ meV. We quote the magnitude, $|\Delta r_P|$.

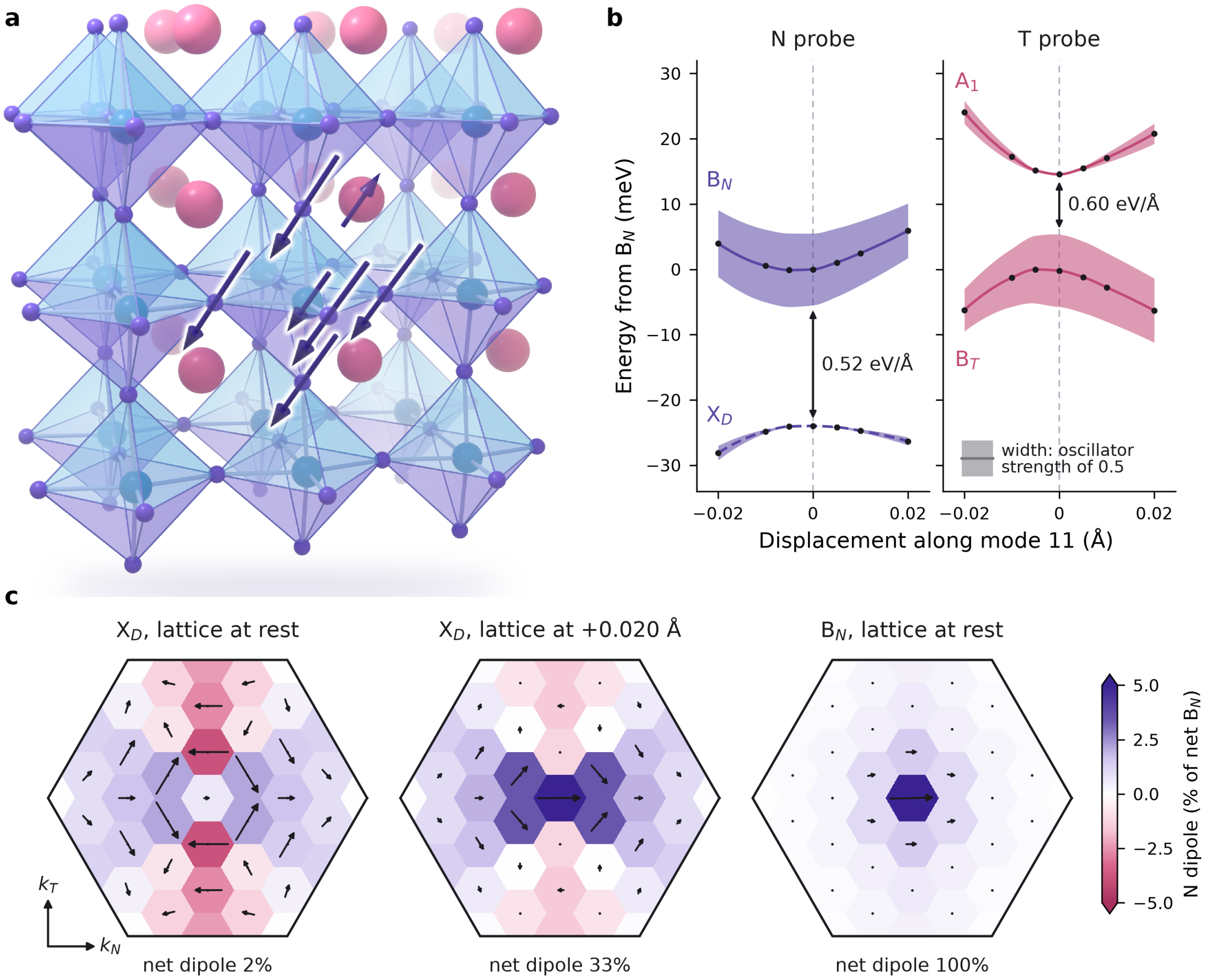

**Fig. 1.** The *E* phonon couples the dark exciton to only one component of the bright doublet. (a) Rhombohedral $BaTiO_3$ (Ba pink, Ti blue, O violet) with arrows showing the atomic displacements of mode 11 (enlarged 150 times). (b) Exciton energies, relative to $B_N$ at rest, against a static displacement along mode 11. Band width denotes oscillator strength and vertical double-headed arrows mark the coupling to mode 11. (c) In-plane dipole in $k$ space, summed along P, where color gives the N component in percent of the net $B_N$ dipole ($B_N$ map divided by 5) and vectors indicate the total in-plane dipole (scaled independently for each map). All panels use the $6^3$ $k$ mesh.

Given that the near cancellation of its dipoles renders $X_D$ dark at rest, we displaced the lattice along mode 11 to lift this constraint (Fig. 1(c)). The displacement mixes in $B_N$ character, whose transition dipoles point along N, so that the contributions near Γ rotate toward that direction. A static shift of +0.020 Å raises the dipole of $X_D$ from 2% to 33% of that of $B_N$.

This same mixing pushes the energy levels apart (Fig. 1(b)). Because $X_D$ lies below it, $B_N$ moves upward for either sign of the displacement. By contrast, $B_T$ shifts downward through repulsion from the $A_1$ exciton located about 15 meV above. This second interaction is comparable to $X_D$–$B_N$, so both polarizations respond strongly, each through a different exciton.

Insofar as static distortions omit the energy exchanged with the phonon, they cannot describe a resonance. Accordingly, we calculated the absorption under periodic motion at different phonon frequencies (Fig. 2(a)). Without coupling, the replica of $X_D$ would cross $B_N$ when the phonon energy matches their separation. However, the $X_D–B_N$ interaction opens an energy gap there, and the two resulting branches share the N oscillator strength. As the phonon frequency increases at fixed amplitude, spectral weight transfers from the upper branch to the lower one. Importantly, mode 11 falls inside this mixing region, since $\delta$ is smaller than the gap $2|V|$.

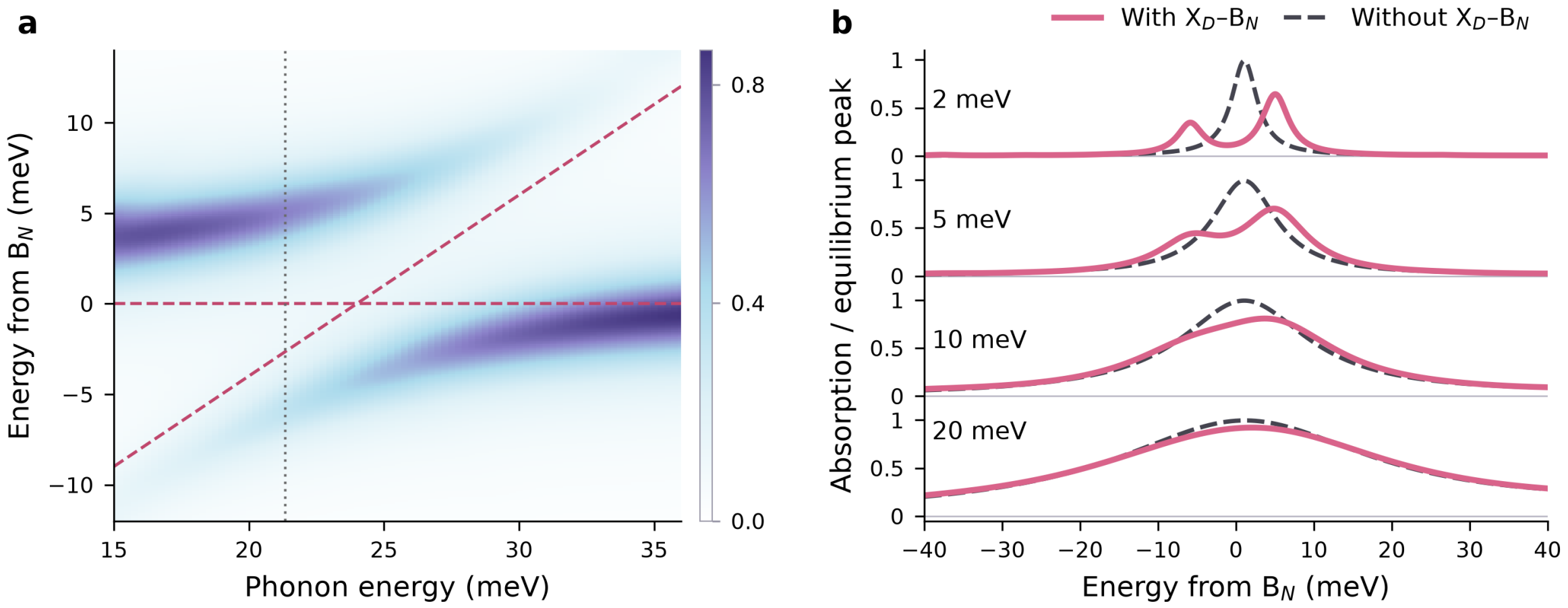

**Fig. 2.** The $X_D–B_N$ hybridization is no longer resolved above about 6 meV linewidth. (a) N-polarized absorption at 2 meV linewidth ($6^3$, eight excitons). Dashed lines: uncoupled $B_N$ and $X_D + \hbar\Omega$. Dotted line: drive energy. (b) N-polarized spectra with and without $X_D–B_N$. Both panels: divided by the equilibrium peak at each linewidth.

The origin of these two branches was established by carrying out the $6^3$ calculation without the linear $X_D–B_N$ coupling, whereby they collapse into a single feature (Fig. 2(b)). In the full calculation, linewidth broadening causes both maxima to merge by 6 meV on every mesh. Notwithstanding this merging, the component that oscillates at $2\Omega$ with probe delay retains the signature of the mixing. The leading term of the borrowed intensity scales with the square of the lattice displacement and thus peaks twice per phonon period. Moreover, other excitons contribute at $2\Omega$, with the T probe constraining how much of the N response they can explain. For $\gamma = 20$ meV, the full N signal exhibits only a shallow dip where the joint fit without $X_D–B_N$ predicts a deep minimum (Fig. 3(a)). On the other hand, the same fit reproduces both lobes of the T spectrum (Fig. 3(b)), so the mismatch lies in the channel of the dark exciton.

We tested this identification by repeating the fits with simulated noise. At a noise level of 0.10% of the equilibrium peak per quadrature, we detect the $X_D–B_N$ coupling in more than 99% of the simulated data sets at both 20 and 35 meV (plotted in Fig. 3(c)). This rate extends to signals computed on the $8^3$ and $10^3$ meshes and fitted with matrix elements from coarser ones. A stricter test simultaneously fits the linewidth and varies the couplings in the simulated data, tolerating noise up to 0.05% at 20 meV and 0.025% at 35 meV on every mesh for mode 11 alone (Appendix).

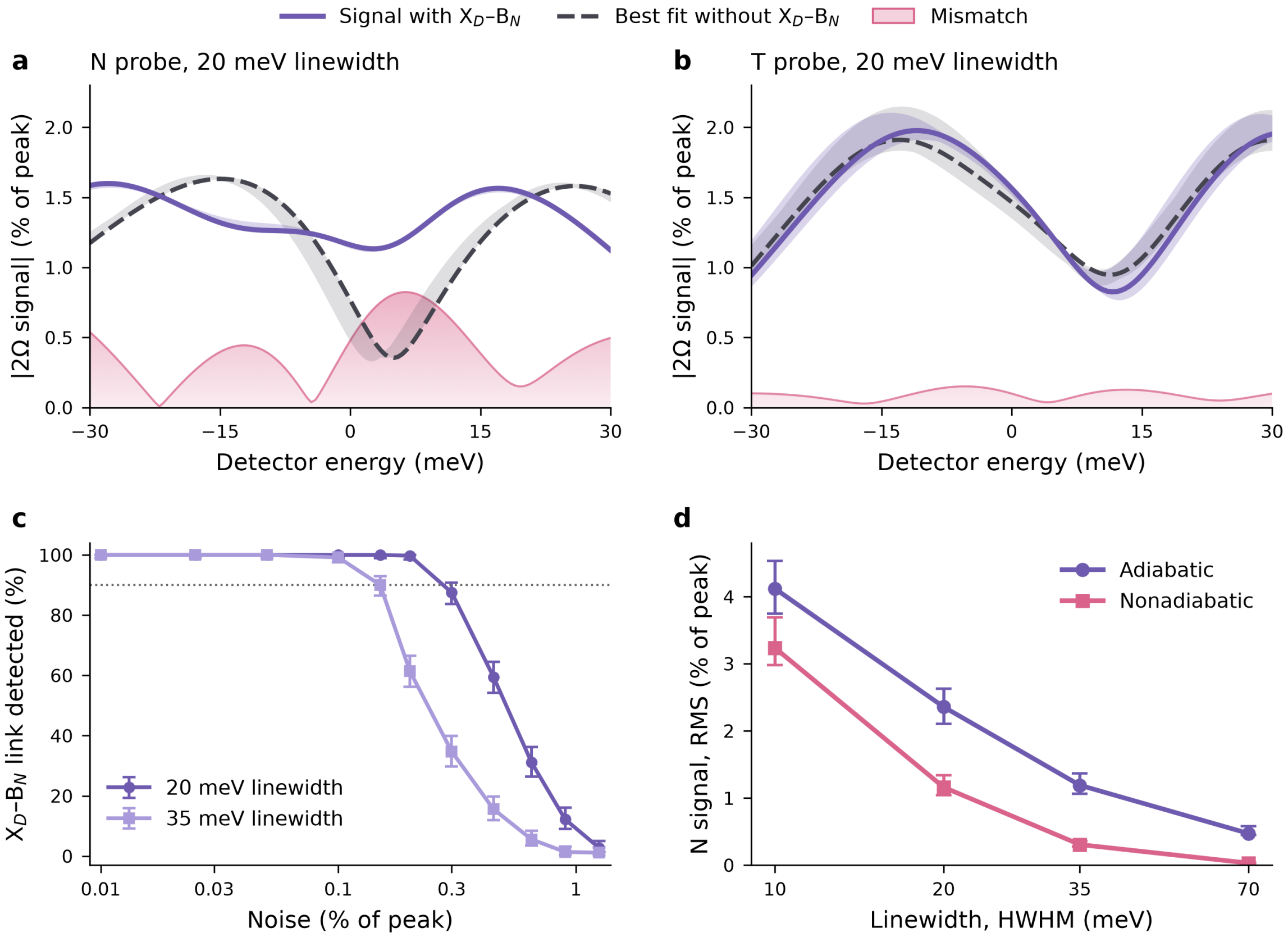

**Fig. 3.** The $2\Omega$ response identifies the dark exciton where absorption shows a single peak. (a) Modulus of the simulated $2\Omega$ signal for the N probe at 20 meV linewidth (solid) and best joint fit without $X_D$–$B_N$ (dashed). Shaded area: modulus of their complex difference. (b) Same for the T probe. Energies: from $B_N$. Lines: $6^3$ energies, eight excitons. Bands: range over the $6^3$, $8^3$ and $10^3$ energies with 8 and 12 excitons. (c) Detection rate of $X_D$–$B_N$ at two linewidths, with 95% confidence intervals. (d) Root-mean-square (RMS) parts of the N signal: median and range of ten calculations. All panels use mode 11 only.

Adiabatic and nonadiabatic contributions, separated in Fig. 3(d), both oscillate at $2\Omega$ and partly cancel for N. Broadening the linewidth accelerates the decay of optical coherence, affording less time for substantial lattice motion during the optical response. As a result, the nonadiabatic component diminishes faster than its adiabatic counterpart, falling from roughly half the adiabatic amplitude at 20 meV to less than a tenth at 70 meV.

Lattice anharmonicity also triggers atomic motion at $2\Omega$. An $A_1$ mode at 33.7 meV shifts $B_N$ and $B_T$ by nearly equal amounts and contributes appreciably to both spectra. In light of this effect, we incorporated this mode and an *E* mode at 37.0 meV into the simulated spectra of the stricter test on $6^3$ [29]. For 35 meV and 0.05% noise, fits that omit them detect the $X_D$–$B_N$ coupling in 43.3% of 360 data sets. Adding them to the fit and its calibration raises this rate to 98.3% and resolves a departure from the adiabatic response in 59.7%. The higher rate for the coupling reflects the fact that it also shapes the adiabatic signal.

Probe polarization also determines which excitons displace charge along P, as seen by decomposing the increase of $|\Delta r_P|$ (Fig. 4(a)). The equilibrium displacement is larger in magnitude for $X_D$ than for $B_N$ [29], and sharing optical weight between them should raise $|\Delta r_P|$ for N (Appendix). For $\gamma = 2$ meV, $X_D$ contributes almost exclusively for N and the $A_1$ exciton for T, in line with the mirror symmetry of each probe. The higher pair $E^{(2)}$ enters both polarizations, weighted on each mesh by its energy relative to $B_N$ [29]. Removing $X_D$–$B_N$ lowers the displacement for N in the ten calculations at 5, 10 and 20 meV. Conversely, at 2 meV with the $8^3$ energies, $E^{(2)}$ more than offsets this loss [29]. From 5 to 35 meV, T gives the larger increase in all ten (Fig. 4(b)). The magnitude of this enhancement depends on the mesh through the exciton energies and optical weights, while mirror symmetry fixes the excitons for each polarization.

The mean displacement of the electron relative to the hole points opposite to the Ti off-centering (depicted in Fig. 4(c)). For a linewidth of $\gamma = 5$ meV and the $6^3$ data, the phonon raises its magnitude from 0.059 Å at rest to 0.070 Å for N and 0.084 Å for T.

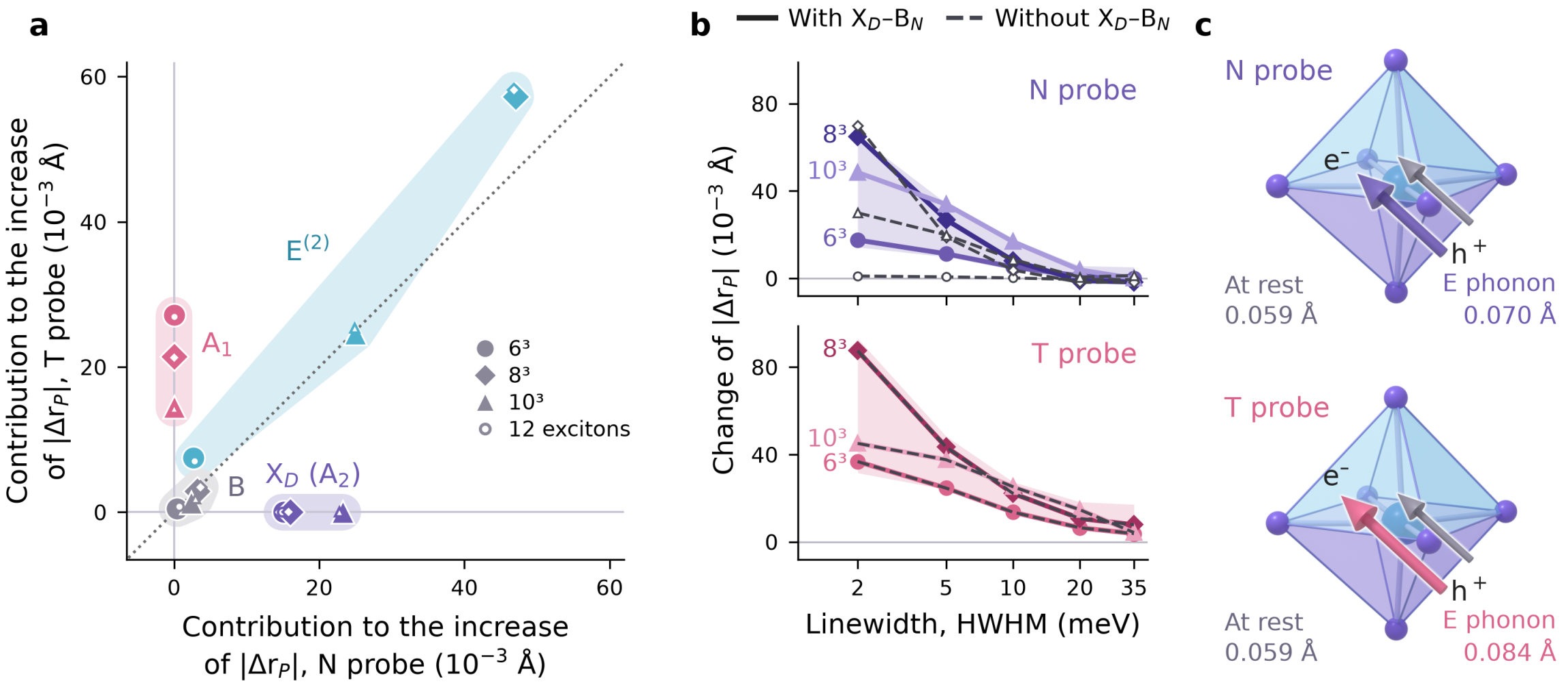

**Fig. 4.** Probe polarization selects the excitonic contributions to electron–hole separation. (a) Direct contribution of each exciton to the phonon-induced increase of $|\Delta r_P|$ at 2 meV linewidth for each mesh. B: bright pair. $E^{(2)}$: second *E* pair. Dotted line: equal contributions. (b) Change relative to the lattice at rest. Lines: 8 excitons. Bands: ten calculations. (c) Mean polar displacement at rest (gray) and with the phonon (colored) for $6^3$ at 5 meV, with arrows enlarged 26 times.

In this Letter, we predict that a coherent phonon can reveal a dark exciton in rhombohedral $BaTiO_3$ at linewidths that merge the absorption peaks. The signature persists, since a frozen distortion already permits this state to borrow oscillator strength. Comparing both polarizations then separates this mixing from the common shift induced by lattice anharmonicity. Across linewidths of 5–35 meV, the probe polarization that uncovers the dark exciton is orthogonal to the one that yields the larger increase in electron–hole displacement. Each polarization preferentially selects different excitonic channels, suggesting a route to controlling charge displacement with light. Ultimately, this approach outlines a general strategy to search for dark excitons in other crystals where a coherent phonon mixes a dark state with only one member of a bright doublet.

## Acknowledgments

C.P.H., M.E.S., R.F., and F.I. acknowledge support from the Uruguayan institutions CSIC, ANII and PEDECIBA-Química.

## AI use disclosure

During the preparation of this work, the authors used Claude (Anthropic) and ChatGPT (OpenAI) to assist with the revision of the manuscript text. After using these tools, the authors reviewed and edited the material as needed and take full responsibility for the content of the publication.

## Conflict of interest

The authors declare no competing interests.

## Data availability statement

Data used and produced in the development of this work will be made available from the corresponding author upon reasonable request.

## Appendix

**Electronic structure.** We employed the projector augmented-wave (PAW) method [32] in GPAW 26.7.0 with the PBEsol functional [33] on a $\Gamma$-centered $6 \times 6 \times 6$ ($6^3$) mesh, without spin–orbit coupling. Full-frequency $G_0W_0$ corrections [34] enter a singlet BSE [35] with nine valence and five conduction bands. The $8^3$ and $10^3$ calculations utilized quasiparticle corrections interpolated from $6^3$. The displacement patterns of modes 10 ($A_1$) and 11 ($E$) are those of our previous work [21]. The N-polarized equilibrium spectrum reported therein has a nearly dark lowest exciton 24 meV below the first bright state on the $6^3$ mesh. Here, we identify its symmetry and selective coupling.

**Exciton basis and couplings.** Central differences at ±0.010 Å gave $\Lambda$ and $\Lambda_2$ in the basis of the equilibrium excitons [29]. Expanding Eq. (1) in $e^{-in\Omega t}$ produces the Floquet matrix for the states $|S, n\rangle$, shifted by $-n\hbar\Omega$:

$$\mathcal{F}_{nm} = H^{(n-m)} - n\hbar\Omega\, \delta_{nm} I, \qquad \text{(A1)}$$

with $H^{(0)} = H_0 + A^2\Lambda_2/4$, $H^{(\pm 1)} = A\Lambda/2$ and $H^{(\pm 2)} = A^2\Lambda_2/8$. The matrix element $V$ connects $|B_N, 0\rangle$ to $|X_D, -1\rangle$. To assess the dependence on mesh and basis size, we compared ten calculations, with eight or twelve excitons: six combined all matrix elements from the $6^3$ mesh with selected exciton energies from $6^3$, $8^3$, or $10^3$, whereas the other four took the exciton energies and all matrix elements from the BSE on $8^3$ or $10^3$.

**Identification test.** We fit the quadratures of the N and T spectra jointly within ±30 meV of $B_N$. Frozen spectra come from static distortions along the trajectory and periodic ones from the Floquet matrix. The null models for the dark exciton set $\Lambda_{X_D B_N}$ to zero, retain $X_D$ and the quadratic coupling, and allow both types of spectrum, while those for the nonadiabatic part are frozen. The competing linear couplings are adjusted independently within ±20%, and the phonon amplitude, an energy offset and one complex gain per probe are free. We add correlated Gaussian noise and set the detection threshold from simulations of the null models [29]. In the stricter test, one shared linewidth spans 15–50 meV and the competing couplings vary by ±40%. At least 90% detection and at most 5% false positives are required, with one-sided 95% confidence bounds.

**Displacement of a hybridized pair.** The Supplemental Material supplies the electron–hole position operator in the BSE basis [29,36]. For an isolated pair with an exactly dark $X_D$ and fixed dipole and position operators, Eq. (2) reduces, in the limit of two well-resolved resonances inside the window, to

$$\Delta r_{P,N} - \Delta r_{P,N}^{\text{eq}} = \frac{2|V|^2}{\delta^2 + 4|V|^2} \left( \Delta r_P^{X_D} - \Delta r_P^{B_N} \right), \qquad \text{(A2)}$$

where $\Delta r_P^{X_D}$ and $\Delta r_P^{B_N}$ belong to the unmixed states and $\Delta r_{P,N}^{\text{eq}}$ is the value with the lattice at rest.

**Proposed experiment.** The identification could be tested via terahertz-pump, ultraviolet-probe transmission on a freestanding $BaTiO_3$ membrane (10–20 nm) containing a single ferroelectric domain in the probed area, cooled below the 183 K bulk rhombohedral transition [13], with P oriented normal to the surface. With both beams incident along P, a phase-stable narrowband pulse centered at 5.16 THz [37,38] and polarized along T would excite mode 11. For an amplitude of 0.020 Å and a phonon damping of 0.5–5 meV, the calculated Born charges yield internal fields of 0.08–0.80 MV/cm. This amplitude is comparable to the root-mean-square Ti displacements of about 0.03 Å inferred from terahertz-pump measurements on $BaTiO_3$ films [39]. A weak 40 fs probe centered near the bright exciton (4.6 eV in our calculations) would traverse the membrane with N or T polarization.

Scanning the delay in 10–20 fs steps throughout the oscillation lifetime would sample the 97 fs period of the $2\Omega$ signal for a joint N–T fit, with and without $X_D$–$B_N$. For linewidths of 20–35 meV, the calculated $2\Omega$ signal reaches 1–2% of the equilibrium absorption peak. Although the resulting transmission change scales with membrane thickness, ultraviolet spectrometers can register relative differences of about 0.01% after signal averaging [40].

# Detecting Dark–Bright Exciton Mixing in a Ferroelectric with a Coherent Phonon

C. Pereyra Huelmo, Marc E. Segovia, Ricardo Faccio, and Federico Iribarne

Supplemental Material

**Contents.** 

**1. Electronic structure.** The PAW datasets [32] treat 10, 12 and 6 valence electrons for Ba, Ti and O. The PBEsol calculations [33] were spin unpolarized, with a plane-wave cutoff of 700 eV and 120 bands. The full-frequency $G_0W_0$ corrections [34] used 270 bands and response cutoffs up to 150 eV, and the quasiparticle energies were extrapolated to infinite cutoff. We solved the BSE [35] in the optical limit within the Tamm–Dancoff approximation, with nine valence and five conduction bands, which gives 9720 electron–hole transitions on the $6^3$ mesh. The direct kernel used static screening in the random-phase approximation with 100 bands and a 50 eV cutoff, and the bare exchange contains the microscopic components, $G \neq 0$.

The working cell has edges of 4.0059, 4.0059 and 4.0049 Å and angles $\alpha = \beta = 90.14°$ and $\gamma = 89.85°$. The fractional coordinates are (0.0070, 0.0070, 0.0022) for Ba, (0.5191, 0.5191, 0.4902) for Ti, and (0.4954, 0.4954, 0.0210), (0.4954, 0.9881, 0.5137) and (0.9881, 0.4954, 0.5137) for O. We assigned $X_D$ to $A_2$ by comparison with a symmetrized $R3m$ cell, whose atoms lie within 0.5 mÅ of these positions. In that cell the $k$-resolved transition dipoles of $X_D$ are invariant under the threefold rotation and change sign under the three mirrors, as $A_2$ requires. The small departure from the ideal symmetry gives $X_D$ a weak residual dipole. All directions refer to the Cartesian frame of the five-atom cell. Projecting the N and T dipoles onto the first bright pair defines the normalized states $B_N$ and $B_T$.

**2. Floquet matrix, linewidth and delay-resolved response.** We formed electron–hole overlaps between each displaced geometry and equilibrium, and the unitary polar factor of the exciton overlap matrix placed each displaced Hamiltonian in the equilibrium basis. The displacement along T lowers the point group from $C_{3v}$ to $C_s$, which places $X_D$ and $B_N$ in $A''$ and the $A_1$ exciton and $B_T$ in $A'$. The Hamiltonian is expanded to second order in the displacement, and the optical dipoles and the position matrix to first order. The Floquet basis keeps the harmonics with $|n| \leq 11$ for eight excitons and $|n| \leq 15$ for twelve. Figure S1(a) shows the first eight excitons and their linear couplings to the bright doublet. The remaining couplings between excitons that are odd under the mirror are 0.31 and 0.17 eV/Å, between $X_D$ and the N components of $E^{(2)}$ and $E^{(3)}$, the next two $E$ pairs. Between even excitons they are 0.19 and 0.25 eV/Å, between $A_1$ and the T components of these pairs. The two pairs are coupled by 0.21 eV/Å. Couplings between the odd and even sectors are at most 0.02 eV/Å, and diagonal elements reach 0.32 eV/Å. The intensity of $E^{(2)}$ for N light is 1.1% of that of $B_N$ here and 3.5% in the independent GPAW calculation of Section 12. The homogeneous half width $\gamma$ sets the coherence time $\hbar/\gamma$ of the optical amplitude and corresponds to the homogeneous part of the width in a measured spectrum.

With eight excitons, mode 11 has $\delta$ = 2.65, 5.63 and 7.62 meV and $|V|$ = 5.16, 4.67 and 5.13 meV on the $6^3$, $8^3$ and $10^3$ meshes. The absorption maxima for $\gamma = 2$ meV lie at −5.85 and +5.05 meV relative to $B_N$ for $6^3$, −7.80 and +4.80 meV for $8^3$, and −10.00 and +4.45 meV for $10^3$. The depth of the valley is $1 - S_{\mathrm{v}}/S_{\mathrm{w}}$, where $S_{\mathrm{v}}$ is the minimum between the two maxima and $S_{\mathrm{w}}$ the weaker maximum. In the $6^3$ spectrum it falls from 68% at 2 meV to 5% at 5 meV (Fig. S2). Broadening merges the maxima by 5 meV for $8^3$ and by 6 meV for the other two meshes. Removing $X_D$–$B_N$ leaves a single maximum at 2 meV for $6^3$ and valleys 3% and 0.7% deep for $8^3$ and $10^3$, which close by 3 meV. These calculations take the exciton energies and all matrix elements from their own mesh. Figure S2(c) varies only the exciton energies, and its three valleys close by 6 meV. The T spectrum is practically unchanged when $X_D$–$B_N$ is removed (Fig. S2(b)), as expected from the opposite parity of $B_N$ and $B_T$.

Let $\mu_{\alpha,0}$ collect the Fourier components of the transition dipole for polarization $\alpha$, and let $\mu_{\alpha,\ell}$ denote that column shifted by $\ell$ harmonic indices, whose element $n$ is element $n - \ell$ of $\mu_{\alpha,0}$. With $\mathcal{G}(\omega) = (\hbar\omega - \mathcal{F} + i\gamma)^{-1}$, the cycle-averaged absorption is proportional to $-\mathrm{Im}\, \mu_{\alpha,0}^{\dagger} \mathcal{G}(\omega) \mu_{\alpha,0}$. The Gaussian probe is centered on $B_N$ and has an intensity full width at half maximum of 40 fs. The product of the conjugate probe field and the induced polarization at output energy $\hbar\omega$ has Fourier coefficients proportional to

$$K_{\alpha}^{(\ell)}(\omega) = \mathcal{E}^{*}(\omega)\, \mathcal{E}(\omega - \ell\Omega)\, \mu_{\alpha,\ell}^{\dagger}\, \mathcal{G}(\omega - \ell\Omega)\, \mu_{\alpha,0}, \qquad (\mathrm{S1})$$

where $\mathcal{E}(\omega)$ is the spectral field of the undelayed probe. Each harmonic describes the interference between probe components separated by $\ell\Omega$. Its absorptive part, $C_{\alpha}^{(\ell)} = \left[\left(K_{\alpha}^{(-\ell)}\right)^{*} - K_{\alpha}^{(\ell)}\right]/(2\pi i)$, is the coefficient of $e^{-i\ell\Omega t_d}$. We plot $2\left|C_{\alpha}^{(2)}\right|/S_{\mathrm{pk}}$, where $S_{\mathrm{pk}}$ is the higher of the equilibrium peaks for the two probes. In the adiabatic reference we evaluate each harmonic of the static response at the midpoint energy $\hbar(\omega - \ell\Omega/2)$ and apply the same probe factors. The nonadiabatic part is the complex Floquet coefficient minus the adiabatic one.

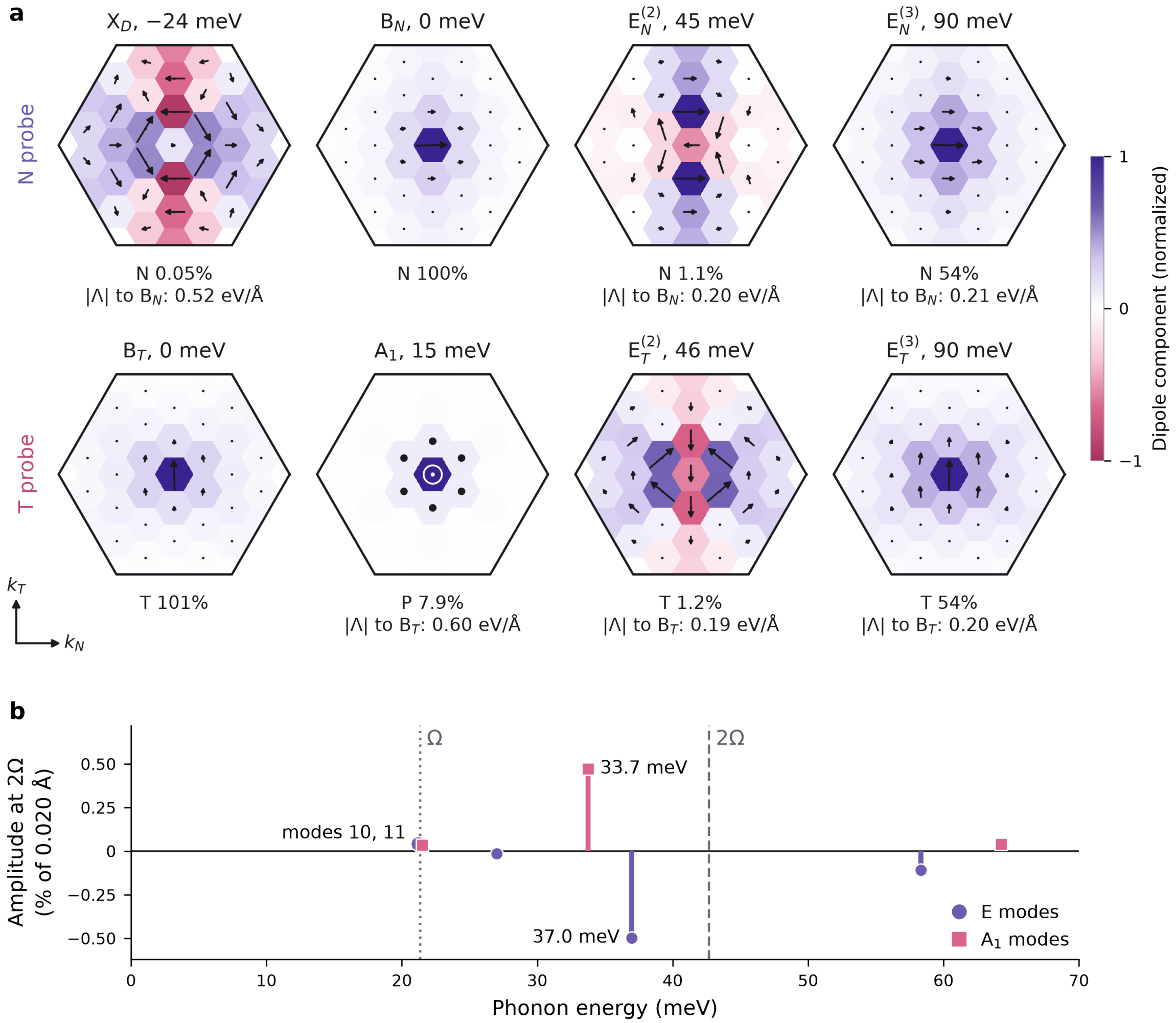

**Fig. S1.** The eight lowest excitons and the lattice response at $2\Omega$. (a) Transition dipole of each exciton at rest, resolved in $k$ space and summed along P, as in Fig. 1(c). The upper and lower rows hold the excitons that are odd and even under the mirror. $E^{(2)}$ and $E^{(3)}$ are the next two $E$ pairs. Titles: energy from $B_N$. Color: dipole component along N in the upper row and along T in the lower row, except for $A_1$, where it is along P. Each map is normalized to its largest value. Arrows: in-plane dipole. Circled dot: dipole along +P. Below each map: intensity for the polarization shown, relative to $B_N$, and modulus of the linear coupling $\Lambda$ of mode 11 to the bright exciton of the same row. (b) Amplitude of each $A_1$ and $E$ optical mode at $2\Omega$ against its energy, when mode 11 moves with $A = 0.020$ Å, from the $6^3$ forces for undamped modes. The sign is that of the $\cos 2\Omega t$ term and follows the direction chosen as positive for each mode. Vertical lines: drive energy $\hbar\Omega = 21.34$ meV and $2\hbar\Omega = 42.68$ meV.

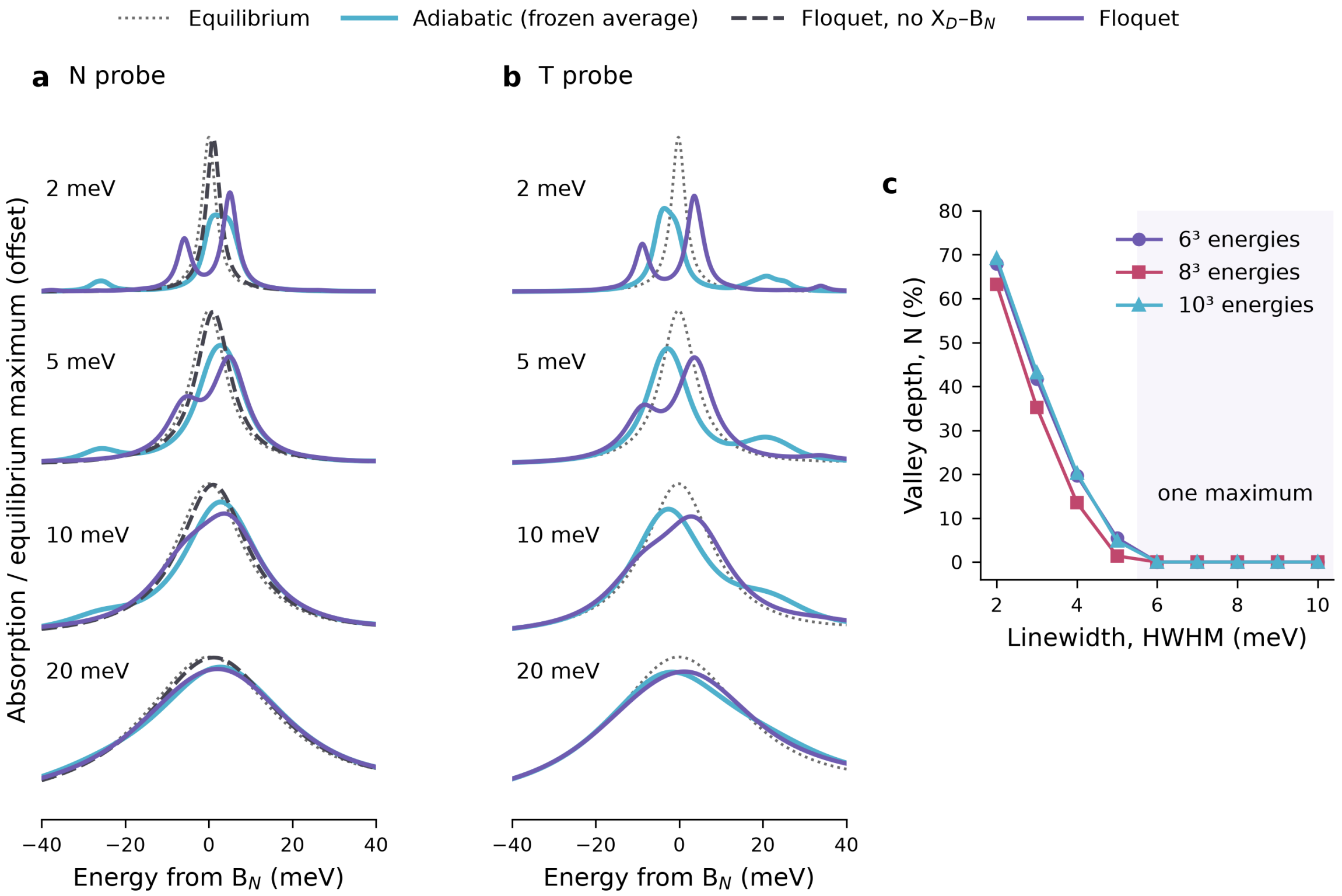

**Fig. S2.** Absorption spectra and doublet resolution. (a) N and (b) T spectra at four linewidths (HWHM), with $6^3$ energies and eight excitons, offset vertically. Adiabatic: average of the static spectra over one phonon period. Floquet: cycle-averaged absorption under periodic motion. (c) Depth of the valley between the two N maxima, relative to the weaker one. The three curves differ only in the exciton energies. Shaded region: a single maximum.

**3. Static distortions and dipole maps of Fig. 1.** For Fig. 1(c) we fixed one phase per exciton and summed the BSE amplitudes, weighted by the ratio of each PAW momentum matrix element to its Kohn–Sham transition energy. The maps are summed along P, and each tile shows the calculated value for one column of the $6^3$ mesh. The figure shows the real part, because the imaginary part cancels between $k$ and $-k$. The net dipole of $X_D$ at rest is 2% of that of $B_N$ in amplitude and 0.05% in intensity, and reaches 33% in amplitude with the lattice held at +0.020 Å. In Fig. 1(b), the N-polarized strength of $X_D$ is 11% of the $B_N$ value at +0.020 Å and 20% at −0.020 Å. We computed the quasiparticle corrections at ±0.010 Å and scaled their changes linearly for the static distortions at ±0.005 and ±0.020 Å.

**4. Dependence on the $k$ mesh.** The $k$ mesh changes the relative energies of the excitons and therefore their distance from the phonon resonance (Table S1). The $B_N$–$X_D$ separation, which is also the phonon energy at which the uncoupled replica of $X_D$ crosses $B_N$, increases from 23.99 to 26.97 and 28.96 meV on the $6^3$, $8^3$ and $10^3$ meshes. The size of the increase in $|\Delta r_P|$ varies accordingly, whereas the identification of $X_D$ and the selection of excitons by polarization hold for the three meshes. Ten calculations test the sensitivity to this variation, with models of eight or twelve excitons. Six of them, called the $6^3$ set, use the dipoles, couplings and position matrix from $6^3$. Their energies of $X_D$, the $A_1$ exciton and the next pair (states 0, 3, 4 and 5 by index) relative to $B_N$ are taken from $6^3$, $8^3$ or $10^3$. Four calculations take the exciton energies and all matrix elements from the BSE on $8^3$ or $10^3$ (the $8^3$ and $10^3$ sets). The quasiparticle corrections at ±0.010 Å along mode 11 are interpolated from $6^3$ for each geometry in these sets. The couplings of $X_D$ to $B_T$ and of the $A_1$ exciton to $B_N$ are at most 0.001 eV/Å.

**Table S1.** Exciton energies and couplings of mode 11 on the three $k$ meshes, with eight excitons. The $E^{(2)}$ energy is that of its N component.

| Quantity | $6^3$ | $8^3$ | $10^3$ |
| --- | --- | --- | --- |
| $B_N$–$X_D$ separation (meV) | 23.99 | 26.97 | 28.96 |
| Detuning δ (meV) | 2.65 | 5.63 | 7.62 |
| $\lvert V\rvert$ (meV) | 5.16 | 4.67 | 5.13 |
| $X_D$–$B_N$ coupling (eV/Å) | 0.516 | 0.467 | 0.513 |
| $A_1$–$B_T$ coupling (eV/Å) | 0.604 | 0.511 | 0.458 |
| $E^{(2)}$ above $B_N$ (meV) | 45 | 20 | 9 |

The increase in $|\Delta r_P|$ is larger for T in all ten calculations at 5, 10, 20, 28 and 35 meV. Figure 4(b) shows 2, 5, 10, 20 and 35 meV. With eight excitons and a 20 meV linewidth, the changes for N and T are 2% and 11% with $6^3$ energies, −2% and 15% with the $8^3$ set, and 11% and 42% with the $10^3$ set. For 2 meV, the $8^3$ values of $|\Delta r_P|$ grow from 0.066 to 0.131 Å for N and from 0.067 to 0.154 Å for T. The $10^3$ set gives nearly equal increases, from 0.037 to 0.086 Å for N and from 0.040 to 0.085 Å for T. For 5 meV, the $10^3$ value rises from 0.045 Å at rest to 0.078 Å for N and 0.083 Å for T. Its equilibrium value falls to 0.003 Å at 35 meV, and Fig. 4(b) therefore shows the increase in Å. The phonon then adds 0.004 Å for T and changes the N value by less than $10^{-4}$ Å.

Removing $X_D$–$B_N$ redistributes the light among the remaining excitons, and the result combines their response with the loss of $X_D$. The displacement for N becomes smaller in all ten calculations at 5, 10 and 20 meV. For 2 meV and eight excitons, the increase for N passes from 30% to 2% with $6^3$ energies, from 98% to 105% with the $8^3$ set and from 131% to 81% with the $10^3$ set. When the $8^3$ and $10^3$ energies are combined with the $6^3$ set, all or most of the increase remains. The T probe gives equal values with and without the coupling.

**5. Competition between excitons.** The pair $E^{(2)}$ offers a second route to the increase of $|\Delta r_P|$. It lies 45, 20 and 9 meV above $B_N$ for $6^3$, $8^3$ and $10^3$ and is the main source of variation between meshes in Fig. 4. The $8^3$ separation is close to the phonon energy, which favors the admixture of this pair. With eight excitons and $\gamma = 2$ meV, $|\Delta r_P|$ grows for N and T by 0.018 and 0.037 Å for $6^3$, 0.065 and 0.088 Å for $8^3$, and 0.048 and 0.045 Å for $10^3$. Of these totals, $E^{(2)}$ supplies 0.003 and 0.007 Å, 0.047 and 0.057 Å, and 0.025 Å for each probe. The $X_D$ part for N is 0.015, 0.016 and 0.023 Å on the three meshes, and that of the $A_1$ exciton for T is 0.027, 0.021 and 0.014 Å.

With the $8^3$ set and this linewidth, the $X_D$–$B_N$ coupling adds 0.015 Å through $X_D$ and lowers the $E^{(2)}$ term by 0.020 Å, a net change of −0.005 Å for N. Removing the linear couplings of $E^{(2)}$ to the other excitons turns this change into +0.025 Å. In the $10^3$ set these couplings favor T, and without them the increase is larger for N at 2, 5 and 10 meV. The reduction of the $E^{(2)}$ term appears with the $8^3$ energies and a narrow line, and falls to 0.001 Å at 5 meV. For the other energies, $X_D$–$B_N$ raises that term at 2 meV, by 0.001 Å ($6^3$) and 0.003 Å ($10^3$) within the $6^3$ set and by 0.005 Å in the $10^3$ set.

**6. Position matrix.** In the BSE basis the electron–hole position operator [36] is

$$(\Delta\hat{r}_d)_{SS'} = \sum_{\mathbf{k}} w_{\mathbf{k}} \, \mathrm{Tr}\left[\Psi_S^{\dagger}\left(i\,\partial_{k_d}\Psi_{S'} + \xi_c^d \Psi_{S'} - \Psi_{S'}\xi_v^d\right)\right], \qquad \text{(S2)}$$

where $[\Psi_S(\mathbf{k})]_{cv}$ is the amplitude of exciton S for the transition from valence band $v$ to conduction band $c$, $w_{\mathbf{k}}$ is the integration weight and $d$ is a Cartesian direction. The operator $\Delta\hat{r}_P$ is the projection along P, and the matrices $\xi_c^d$ and $\xi_v^d$ are the conduction and valence Berry connections, $\xi_{mn}^d = i\langle u_{m\mathbf{k}} | \partial_{k_d} u_{n\mathbf{k}} \rangle$. For an exponentially switched monochromatic probe with switching energy γ, the resonant amplitude is $y_\alpha(\omega) = \mathcal{G}(\omega)\mu_{\alpha,0}$. Since $\mathcal{F}$ is Hermitian, $-\mathrm{Im}\,\mu_{\alpha,0}^{\dagger}\mathcal{G}\mu_{\alpha,0} = \gamma\, y_\alpha^{\dagger} y_\alpha$, and Eq. (2) weights each energy by its absorption. In Eq. (2), $\Delta\hat{r}_P$ acts in the full harmonic space and includes the coherences between overlapping resonances. The shift vector of a bound exciton does not depend on light polarization [31]. In our calculation, polarization sets the amplitudes and coherences of the excitons and therefore their contributions to Eq. (2).

We evaluate the covariant derivative in Eq. (S2) with a four-neighbor centered stencil built from the unitary polar factors of neighboring PAW overlaps, and stencils of two to six neighbors test the discretization. The equilibrium displacement for $6^3$, $8^3$ and $10^3$ is −0.096, −0.125 and −0.128 Å for $X_D$, and −0.057, −0.059 and −0.030 Å for $B_N$. The different stencils give −0.044 to −0.019 Å for $B_N$ with $10^3$, and the displacement is larger in magnitude for $X_D$ with every mesh and stencil. $\Delta r_P$ is the signed mean displacement of the electron relative to the hole along P, per absorption event. In the two-level limit of Eq. (A2), the hybrid states on resonance share the oscillator strength of $B_N$ equally, and the displacement is the average of the two unmixed values. The equilibrium values in this section belong to individual excitons, whereas Fig. 4 shows the spectral average of Eq. (2).

**7. Contributions in Fig. 4(a).** Figure 4(b) shows the magnitude under the phonon minus the magnitude at rest. For Fig. 4(a) we subtract the equilibrium value times the identity from the position operator and resolve the change into exciton blocks, with cross terms completing the sum. The mean is negative at this linewidth, and we reverse the sign of each block to obtain its contribution to the magnitude. These values are projections onto the equilibrium excitons, and the figure shows the direct contribution of each one. The terms B and $E^{(2)}$ add the two members of each pair and their mutual coherence. A direct contribution differs from the change produced by removing a coupling, which also alters the weights of the other excitons. Over the ten calculations, interference between excitons contributes from $-5.5 \times 10^{-3}$ to $-0.1 \times 10^{-3}$ Å for N and from $-0.5 \times 10^{-3}$ to $9.4 \times 10^{-3}$ Å for T. Higher excitons contribute at most $1.7 \times 10^{-3}$ Å.

**8. Fits.** The signals in Fig. 3 assume sinusoidal motion of mode 11. The first comparison asks whether the spectra require $\Lambda_{X_D B_N}$, and the second whether the Floquet response differs from the adiabatic one. Each fit uses the two sets of exciton energies that did not generate the signal. The competing couplings are the linear ones of the bright pair to itself, to the $A_1$ exciton and to the next two pairs. Figure 3(c) reports the lower detection rate for signals generated with eight and twelve excitons and the $6^3$ set. The spectra are divided into twenty bins per probe, each one the average of the signal over 3 meV. The fitted phonon amplitude ranges from 0.010 to 0.020 Å, and the energy offset is free within ±10 meV. The complex gain of each probe absorbs an overall scale and phase, and the remaining parameters are common to N and T. In the simulated data with variable parameters, the factors of the competing couplings are drawn uniformly between 0.8 and 1.2, and the amplitude between 0.010 and 0.020 Å. Periodic and frozen spectra are fitted with and without $\Lambda_{X_D B_N}$. For Fig. 3(c) the simulated linewidth is 20 or 35 meV, and the fits choose between these two values. With the $6^3$ set and a noise level of 0.20% the detection rate is 99.7% for 20 meV and 61.4% for 35 meV. Figure S3 separates the simulated signal into adiabatic and nonadiabatic parts, which have opposite signs over much of the spectrum and partly cancel for N (Fig. S3(a)). Integration over the detected energy mixes contributions of different phase and lowers the nonadiabatic part more than the adiabatic one (Figs. S4(d) and S4(e)). The fit errors without $X_D$–$B_N$ are given in Fig. S5(a).

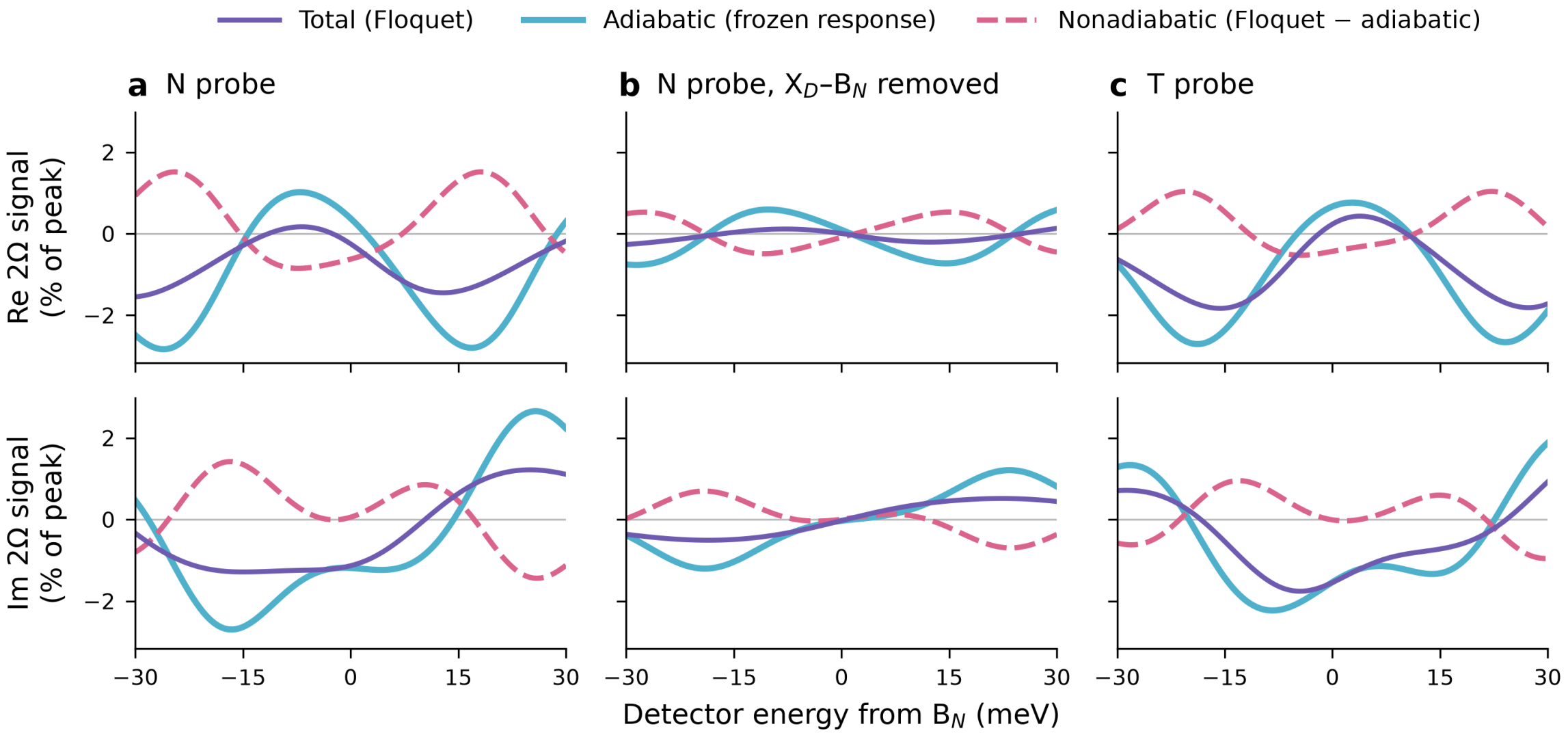

**Fig. S3.** Adiabatic and nonadiabatic parts of the $2\Omega$ signal at 20 meV linewidth, with $6^3$ energies and eight excitons. Real (top) and imaginary (bottom) parts of $2C_{\alpha}^{(-2)}/S_{\mathrm{pk}}$, where $C_{\alpha}^{(-2)}$, the coefficient of $e^{2i\Omega t_d}$, is the complex conjugate of $C_{\alpha}^{(2)}$, for (a) the N probe, (b) the N probe with $\Lambda_{X_D B_N}$ set to zero and no new fit, and (c) the T probe.

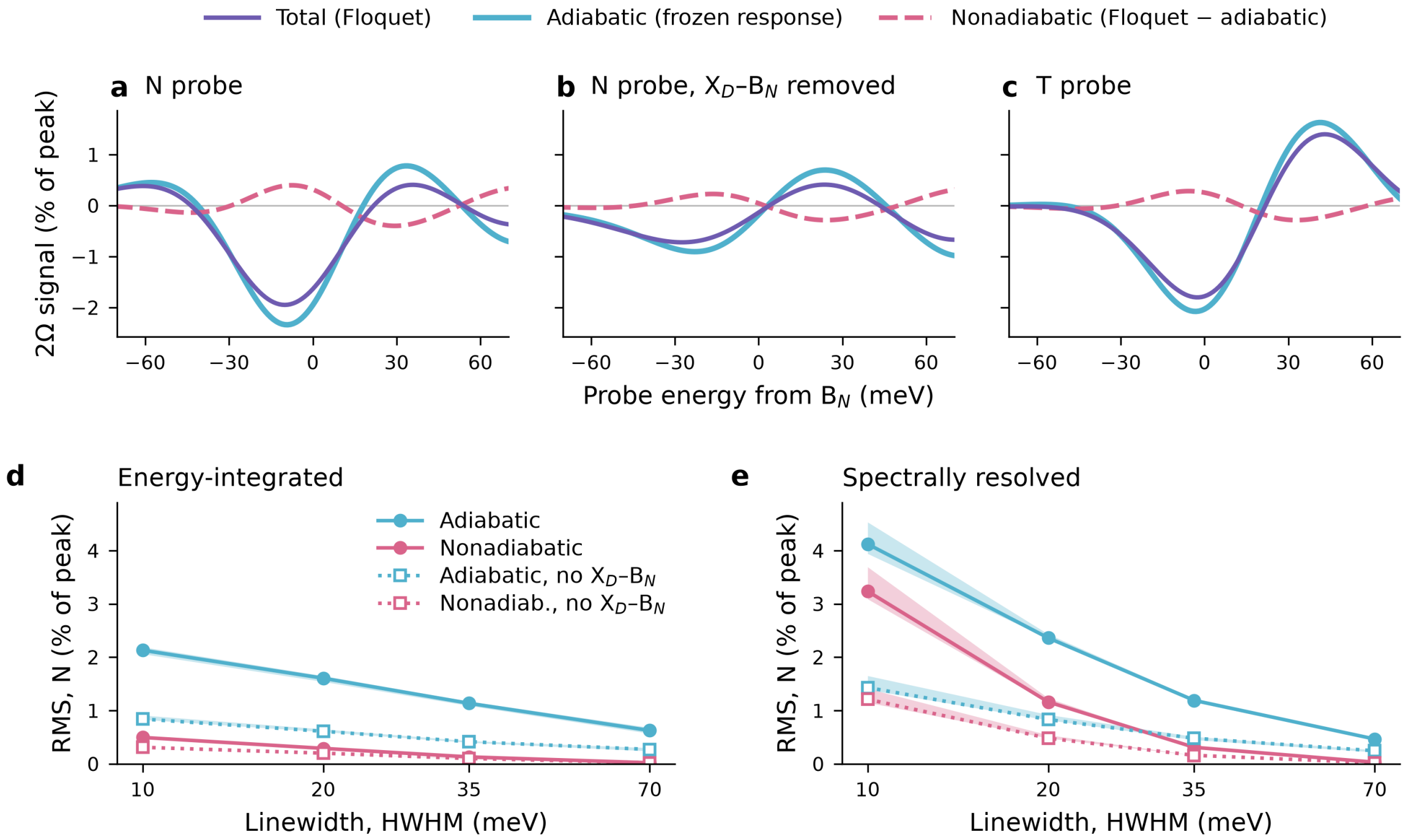

**Fig. S4.** Energy-integrated and spectrally resolved detection. (a)–(c) Real part of the energy-integrated 2Ω signal at 20 meV linewidth against the central energy of the probe, for the cases of Fig. S3. (d, e) RMS modulus within ±30 meV of $B_N$ for the N probe in each readout. In (e) the probe is centered on $B_N$ and the detected energy varies. Lines: medians. Bands: range over the six calculations with the $6^3$ set.

**9. Noise model and detection threshold.** The Gaussian noise has standard deviation $\sigma_n$ per quadrature and is independent between polarizations and quadratures, with a correlation of $\exp(-|i-j|/2)$ between bins i and j. The test statistic is the decrease in the whitened residual sum of squares, in units of $\sigma_n^2$. The threshold at each input linewidth and noise level is the largest of zero and the empirical 99th percentiles from 240 simulations per null model (defined in the Appendix). We validate it with 360 separate realizations per group, equally divided among the three energy sets. The acceptance criteria use one-sided Chernoff bounds, and the error bars in Figs. 3(c) and S5(c) are two-sided Clopper–Pearson intervals. The comparison between the periodic and frozen descriptions includes all couplings. In the stricter test, a single threshold at each noise level applies to all linewidths, and the confidence bounds are evaluated at each point. With mode 11 alone, the largest tested noise level that distinguishes the two descriptions at 28 meV is 0.025%, half the limit for detecting $X_D$–$B_N$. Figure S5(b) gives the detection rate of the nonadiabatic contribution when each fit chooses between 20 and 35 meV. Under this condition and with the $6^3$ set, the largest tested noise levels that meet the criteria are 0.20% at 20 meV and 0.10% at 35 meV for $X_D–B_N$, and 0.30% and 0.05% for the nonadiabatic contribution.

**10. Validation with $8^3$ and $10^3$ signals.** The two tests are applied to signals from the $8^3$ and $10^3$ sets, with thresholds that come from $6^3$ signals. The $8^3$ signals are fitted with the $6^3$ set and $6^3$ or $10^3$ energies, and the $10^3$ signals with the $6^3$ and $8^3$ sets. In the test of Fig. 3(c) with 0.10% noise, the detection rate for $X_D–B_N$ is 100% at 20 meV for both sets, and 99.2% ($8^3$) and 99.7% ($10^3$) at 35 meV. The false-positive rates at 20 and 35 meV are at most 1.9% and 0.8% for $8^3$, and 2.5% and 0.3% for $10^3$. For $8^3$ signals at 35 meV, their upper confidence bounds are 6.9%, 5.8% and 2.6% at noise levels of 0.025%, 0.05% and 0.10%. For $10^3$ signals at 20 meV, the bounds are 3.5%, 5.1% and 3.0% at 0.05%, 0.10% and 0.15%. The $X_D–B_N$ limits are 0.20% at 20 meV for $8^3$ and 0.15% at 35 meV for $10^3$. The nonadiabatic part has a limit of 0.30% at 20 meV for both sets, and 0.025% ($8^3$) and 0.05% ($10^3$) at 35 meV.

In the stricter test, the limits for $X_D–B_N$ are 0.05%, 0.05% and 0.025% at 20, 28 and 35 meV for the two sets of signals. The detection rates at 20 meV and 0.10% noise are 92.2% for $8^3$ and 92.5% for $10^3$, with lower confidence bounds of 88.3% and 88.6%. The nonadiabatic limits are 0.05%, 0.025% and 0.025%, equal to those of $6^3$ signals. For $X_D–B_N$, the $6^3$ signals reach 0.10% at 20 meV and equal limits at 28 and 35 meV.

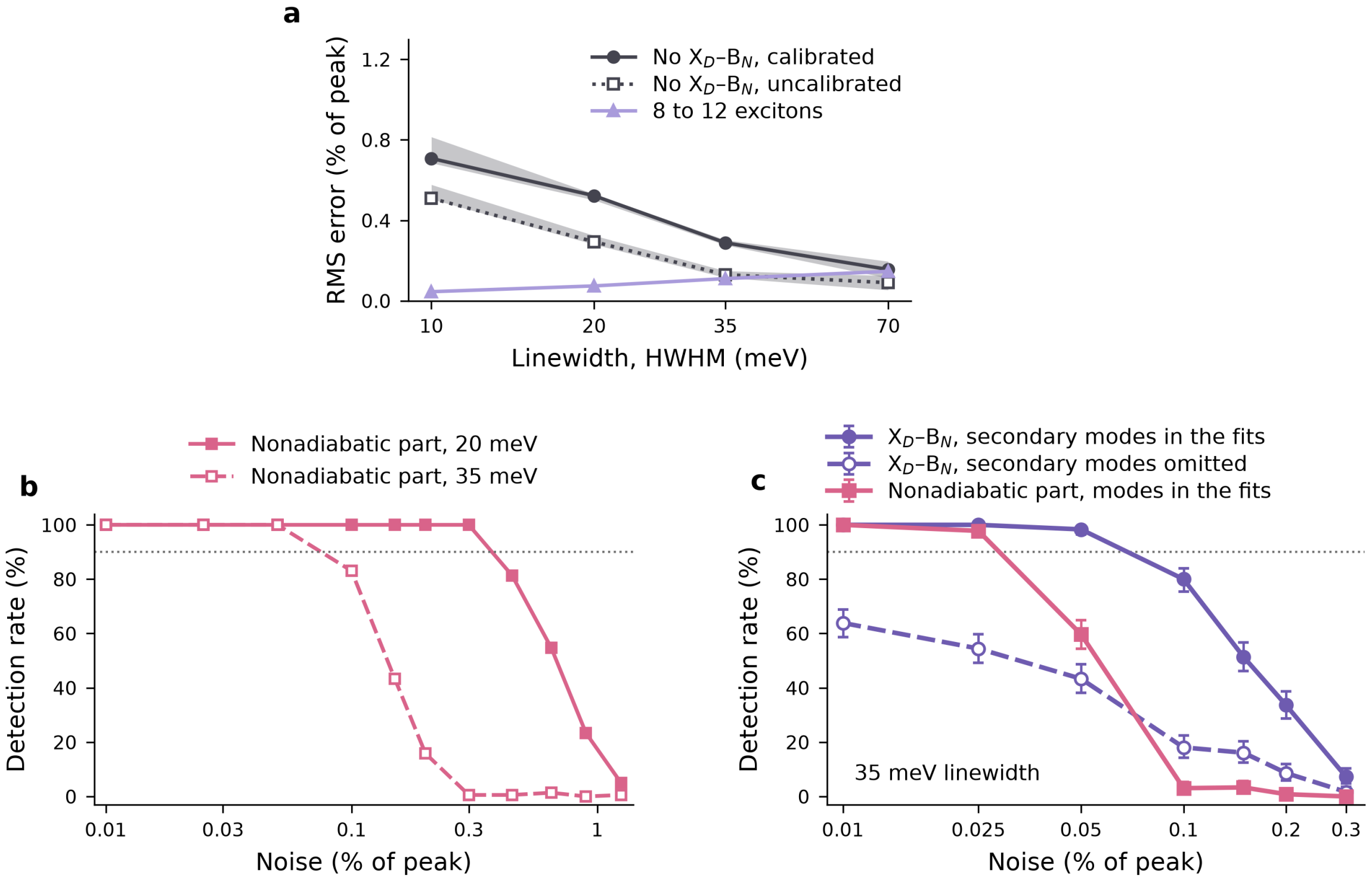

**Fig. S5.** Fit errors and detection rates. (a) Smallest RMS error of the fits without $X_D$–$B_N$, with the competing couplings free within ±20%, for mode 11 alone. Calibrated: one complex gain common to N and T. Uncalibrated: one gain per probe. Triangles: error of the complete eight-exciton model fitted to a signal generated with twelve excitons. Bands: range over the calculations. (b) Detection rate of the nonadiabatic contribution at two linewidths, for mode 11 alone. (c) Detection rates in the stricter test at 35 meV, with the 33.7 and 37.0 meV modes in the simulated signals. The linewidth is free in the fits, and the couplings and the phonon amplitude vary in the simulated data. Filled symbols: these modes are included in the fits (case B of Table S2), also for the nonadiabatic part. Open symbols: they are omitted (case C). Error bars: 95% binomial confidence intervals for 360 data sets per point. Dotted lines in (b) and (c): 90%. Noise is given per quadrature and 3 meV channel.

**11. Control mode and combined displacements.** The predominantly $A_1$ displacement along P (mode 10) serves as a control. We treat combined displacements as additive in the two modes, without mixed derivatives, and both modes follow the drive frequency. The $A_1$ mode alone changes $|\Delta r_P|$ by only about 2%, and the $E$ mode accounts for most of the change under combined motion (Fig. S6(d)). In-line and axial motions give similar values. Figure S6 also compares the response to mode 11 with the adiabatic reference up to 70 meV. For T at this linewidth, the Floquet change is 27–31% with eight excitons and about 11% with twelve, since the equilibrium value nearly cancels in the smaller basis (0.01 against 0.09 Å).

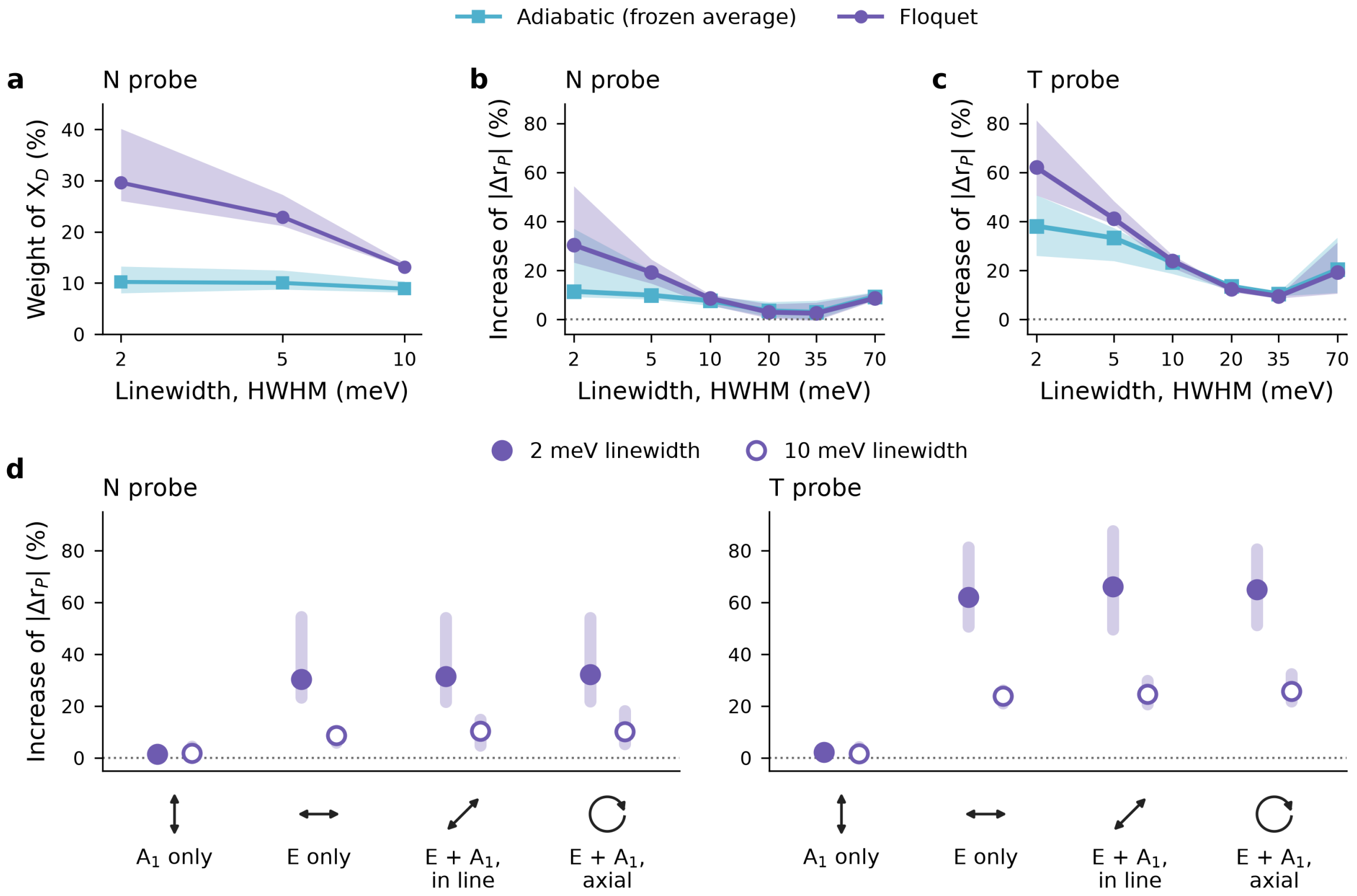

**Fig. S6.** Change of the polar displacement with linewidth and type of motion. (a) Weight of $X_D$ in the state prepared by the N probe, with eight excitons. (b, c) Change of $|\Delta r_P|$ relative to the lattice at rest, for N and T under mode 11. Lines: medians. Bands: range over the calculations with the $6^3$ set, three in (a) and six in (b) and (c). (d) Floquet result for four types of motion: the $A_1$ mode (10), the $E$ mode (11), and the two together with a relative phase of 0° or 180° (in line) or ±90° (axial). Each active mode has an amplitude of 0.020 Å. Symbols: medians. Bars: range over these six calculations, and over the two phases for the combined motions. The drawings are schematic, with P vertical and T horizontal.

**12. Lattice motion at twice the drive frequency.** Cubic anharmonicity of the lattice potential produces a force quadratic in $Q_{11}$, which displaces other modes at zero frequency and at $2\Omega$ [41]. The symmetric product of two $E$ displacements contains $A_1$ and $E$, and the force acts on modes of these two symmetries. We computed zone-center phonons, Born effective charges and the electronic dielectric tensor by density-functional perturbation theory in VASP [42–44]. The calculations used PBEsol [33] with Ba_sv, Ti_sv and O PAW datasets, a 550 eV cutoff, a Γ-centered $6^3$ mesh, 0.05 eV Gaussian smearing and an electronic convergence threshold of $10^{-9}$ eV. The phonons come from the analytic part of the dynamical matrix at Γ, without the direction-dependent nonanalytic correction. After projecting out translations, their energies are 21.20 meV for the $E$ component and 21.50 meV for the $A_1$ mode. The drive energy of 21.34 meV corresponds to the common frequency of 5.16 THz at which our previous work drives both modes [21]. The mode effective charge follows from projecting the Born tensors onto the $E$ displacement pattern [45].

We evaluated forces at fixed cell and ionic coordinates for $Q_{11}$ = 0, ±0.010, ±0.020 and ±0.040 Å along mode 11. The largest residual force component at the reference structure was 0.00152 eV/Å. We subtract the reference forces before extracting the even response,

$$F_{\text{even}}(Q_{11}) = \frac{F(Q_{11}) + F(-Q_{11}) - 2F(0)}{2} = f_2 Q_{11}^2 + \mathcal{O}(Q_{11}^4). \qquad \text{(S3)}$$

We estimated $f_2$ from the two smaller displacements and checked the result with the larger step. Each mass-weighted force projection $f_2^{\nu}$ drives mode ν at zero frequency and at 2Ω. For undamped modes, the two amplitudes in mass-weighted coordinates are $A^2 f_2^{\nu}/(2\omega_{\nu}^2)$ and $A^2 f_2^{\nu}/[2(\omega_{\nu}^2 - 4\Omega^2)]$, where $\omega_{\nu}$ is the frequency of mode ν. We evaluated the forces on $6^3$ and $8^3$ meshes with the $6^3$ dynamical matrix. Summing the displacement vectors of all optical modes at 2Ω gives a maximum atomic displacement of $1.85 \times 10^{-4}$ Å on the $6^3$ mesh (Fig. S1(b)). The projections onto modes 10 and 11 change the optical signal by at most 0.0044% RMS of the equilibrium peak at 20 meV and 0.0033% at 35 meV. Most of the remaining motion lies in the $A_1$ mode at 33.7 meV and the $E$ mode at 37.0 meV, whose optical effect is tested in Section 13. The $A_1$ mode at 33.7 meV has almost equal diagonal couplings to $B_N$ and $B_T$, 11.69 and 11.70 eV/Å, and changes them by about 1.1 meV for the calculated ionic amplitude. The $E$ mode at 37.0 meV acts like the driven phonon, mixing $X_D$ with $B_N$ (0.20 eV/Å) and the $A_1$ exciton with $B_T$ (0.97 eV/Å). We obtained these couplings from the BSE at ±0.010 Å with fixed quasiparticle corrections. For mode 11 this approximation, applied in an independent GPAW calculation, gives 0.584 eV/Å for $X_D$–$B_N$ and 0.714 eV/Å for $A_1$–$B_T$, which are 13% and 18% above the $6^3$ values of Table S1.

**13. Detection with the secondary lattice modes.** We ran the stricter test of the Appendix for three cases with the same noise realizations and the $6^3$ set. In case A, the signals and the models contain mode 11 and the lattice response projected onto modes 10 and 11. Case B adds the static and 2Ω displacements of the 33.7 and 37.0 meV modes to the signals and to all models, through their linear exciton–phonon couplings, with a decision threshold calibrated for them. Case C combines the noisy signals of case B with the models and thresholds of case A. In the three cases, the models without $X_D$–$B_N$ lack only the linear coupling of mode 11. Those of case B retain the coupling between $X_D$ and $B_N$ through the 37.0 meV mode, calculated independently. Table S2 lists the largest tested noise levels at which the $X_D$–$B_N$ coupling meets both detection criteria. For the nonadiabatic part in case B, the limits are 0.10%, 0.05% and 0.025% at 20, 28 and 35 meV.

**Table S2.** Largest tested noise level, in percent of the equilibrium peak per quadrature, that meets the detection and false-positive criteria for $X_D$–$B_N$. The secondary modes lie at 33.7 and 37.0 meV. Dash: no tested level meets both criteria.

| Half width (meV) | A, secondary modes absent | B, secondary modes included | C, secondary modes omitted from the fits |
| --- | --- | --- | --- |
| 20 | 0.10 | 0.10 | 0.05 |
| 28 | 0.05 | 0.05 | 0.01 |
| 35 | 0.025 | 0.05 | — |

For a half width of 35 meV and 0.05% noise, the coupling is detected in 86.7%, 98.3% and 43.3% of the 360 data sets with variable parameters in cases A, B and C. The corresponding rates for the nonadiabatic response are 25.8%, 59.7% and 49.7%. Figure S5(c) shows how the rates of cases B and C change with noise, and the Letter compares these two cases for signals with eight excitons.

These rates correspond to a lattice that follows the reference mechanical trajectory, obtained from the $6^3$ forces for undamped modes. The signals and the fits use the calculated amplitudes and phases of both modes relative to mode 11, and the amplitudes scale with $A^2$. Their couplings come from an independent GPAW calculation, and the transition dipoles are held fixed along these two coordinates. We aligned the two exciton bases with the complex $k$-resolved contributions to the transition dipoles, available in both calculations, and fitted a phase for each isolated exciton and a unitary rotation for each pair. The alignment thus rests on optical projections of the exciton wave functions. It applies to the dark exciton, whose contributions at individual $k$ points are finite and cancel in the sum, as Fig. 1(c) shows.